\documentclass{iopjournal}
\usepackage{ragged2e}
\usepackage{comment}

\begin{document}

\articletype{Paper} 

\title{Thermomagnetic Flux Avalanches Triggered by External Perturbations in Metastable Critical States of Nb Films}

\author{Danusa do Carmo$^{1,4}$\orcid{0000-0002-4131-7560}, Antonio Marcos Helgueira de Andrade$^2$\orcid{0000-0001-5888-9680}, Ana Augusta Mendonça de Oliveira$^3$\orcid{0000-0002-5171-7525}, Wilson Aires Ortiz$^4$\orcid{0000-0002-7778-0979} and Fabiano Colauto$^{4,*}$\orcid{0000-0002-2739-8931}}

\affil{$^1$Brazilian Synchrotron Light Laboratory (LNLS), Brazilian Center for Research in Energy and Materials (CNPEM), Campinas, SP, 13083-100, Brazil}

\affil{$^2$Institute of Physics, Federal University of Rio Grande do Sul, Porto Alegre, RS, 91501-970, Brazil}

\affil{$^3$Federal Institute of Education, Science and Technology of São Paulo (IFSP), São Carlos Campus, São Carlos, SP, 13565-905, Brazil}

\affil{$^4$Department of Physics, Federal University of São Carlos, São Carlos, SP, Brazil}

\affil{$^*$Author to whom any correspondence should be addressed.}

\email{fcolauto@df.ufscar.br}


\begin{abstract}
Thermomagnetic flux avalanches constitute an important source of instability in superconducting thin films, where abrupt vortex motion may produce magnetic noise, voltage transients, and local heating. Here, we investigate the response of metastable critical states in 200-nm-thick Nb films to three different perturbations: perpendicular magnetic-field sweeps, transport-current pulses, and temperature ramps at constant applied field. Magneto-optical imaging and dc magnetometry are combined to correlate the spatial evolution of magnetic flux with the corresponding macroscopic magnetic response. During field sweeps, dendritic flux avalanches occur within a well-defined thermomagnetic instability region bounded by lower and upper threshold fields, while flux penetration remains smooth outside this region. Transport-current pulses trigger dendritic avalanches when applied to an unstable critical state, preferentially from the edge where the transport and shielding currents flow in the same direction. In the thermomagnetically stable regime, the same pulses instead produce a smooth and spatially asymmetric redistribution of magnetic flux. For samples of different widths, the lower threshold field decreases approximately linearly with increasing pulse amplitude, while its zero-current value increases as the sample width decreases. Temperature ramps at constant applied field can likewise destabilize a previously prepared critical state, producing discrete dendritic avalanches below the threshold temperature and smooth flux redistribution once the stable regime is reached. These results show that the response to magnetic, electrical, and thermal perturbations is governed by the stability of the prepared metastable critical state, with sample geometry providing an additional control parameter. This unified picture is relevant for assessing the stability of superconducting thin-film devices subjected to combined electromagnetic and thermal perturbations.
\end{abstract}

\section{Introduction}
  
The prospect of quantum computers solving specific problems more efficiently than classical computers has driven efforts to develop scalable and fault-tolerant quantum hardware \cite{ladd_quantum_2010}.
Superconducting qubits, implemented as Josephson-junction circuits fabricated from superconducting thin films, provide a promising solid-state platform for this purpose \cite{clarke_superconducting_2008}.
While aluminum-based Josephson junctions are widely used in many superconducting-qubit architectures \cite{de_leon_materials_2021}, niobium remains prevalent in other circuit components, including resonators, ground planes, and wiring \cite{siddiqi_engineering_2021,altoe_localization_2022,bruckmoser_niobium_2026}.
Ensuring the performance and reliability of these devices therefore requires control over the electromagnetic response and dissipative processes in superconducting thin films \cite{nulens_catastrophic_2023, datta_magneto-optical_2026}.

In type-II superconductors, this response involves the penetration of magnetic flux in the form of Abrikosov vortices in the mixed state. In the presence of pinning, their macroscopic distribution can be described within the critical-state framework \cite{bean_magnetization_1962}. The resulting metastable flux configurations can become unstable through thermomagnetic feedback: vortex motion dissipates energy, the resulting heating reduces the critical current density, and this reduction facilitates further vortex motion \cite{wipf_magnetic_1967,swartz_model_1968}. Whether a perturbation is damped or develops into a flux jump depends on the coupled thermal and electromagnetic response, including magnetic and thermal diffusion, heat transfer to the substrate, and heat exchange with the surroundings \cite{mints_critical_1981}. 
In sputtered Nb thin films, scanning quantum vortex microscopy has revealed a nanoscale pinning network associated with the granular microstructure, highlighting the role of grain boundaries in vortex trapping\cite{hovhannisyan_scanning_2025}. 
Such pinning provides a microscopic basis for the persistence of metastable critical-state flux distributions. 
The thermomagnetic stability of these distributions under a perpendicular applied field depends on the film geometry, nonlocal electrodynamics, and thermal coupling to the substrate\cite{vestgarden_nucleation_2018}.

Thermomagnetic flux avalanches have been widely observed in superconducting thin films subjected to varying perpendicular magnetic fields, including MgB$_2$ \cite{johansen_dendritic_2002}, Nb \cite{duran_observation_1995}, and many other materials \cite{colauto_controlling_2021}. 
These events often manifest as abrupt flux penetration with a dendritic morphology. 
In Nb films, increasing-field measurements following zero-field cooling have revealed a thermomagnetic instability region in the $H$--$T$ diagram bounded by the temperature-dependent lower and upper threshold fields, $H_1^{\mathrm{th}}(T)$ and $H_2^{\mathrm{th}}(T)$, respectively \cite{colauto_boundaries_2008,colauto_controlling_2021}. 
For $T<T_{\mathrm{th}}$, avalanches may occur within the field interval delimited by these thresholds, whereas for $T_{\mathrm{th}}<T<T_{\mathrm{c}}$, flux penetration proceeds smoothly along the increasing-field branch. Here, \(T_{\mathrm{th}}\) denotes a sample-specific threshold temperature. 

In addition to variations in the applied magnetic field, a transport current can destabilize the critical state of a superconducting film. Bobyl et al. demonstrated that current pulses can trigger dendritic flux avalanches in MgB$_2$ films, both in the critical state established by the initial application of a magnetic field after zero-field cooling and in the remanent state \cite{bobyl_current-induced_2002}. The dendrites nucleate at the edge where the transport and screening currents flow in the same direction. In those experiments, current pulses triggered avalanches at temperatures above the range in which avalanches were observed during slow magnetic-field sweeps. This finding highlights the importance of considering transport-current excitations when assessing the thermomagnetic stability of superconducting devices.

Beyond triggering avalanches, transport currents can also be used to initiate and control local flux penetration. Carmo et al. developed a V-shaped superconducting flux injector at the edge of a Nb film, enabling control of the triggering time and nucleation site, while allowing the extent of flux penetration to be tuned through the pulse amplitude \cite{carmo_controllable_2016}. The injector geometry enhances the local magnetic field near its tip, and the injected flux enters either as a dendritic avalanche or gradually, depending on the temperature, initial applied field, and pulse amplitude. This approach was subsequently extended by cooling the Nb film in the presence of in-plane magnetic fields (\(H_{\parallel}\)), thereby creating a tunable anisotropic critical state. The resulting current-triggered dendrites bent preferentially towards the direction perpendicular to the frozen-in field, while for sufficiently large \(H_{\parallel}\), the avalanche was quenched at the nucleation stage \cite{carmo_active_2018}. These results demonstrate that the response to a current pulse depends not only on the pulse itself but also on the magnetic history and anisotropy of the metastable critical state.

A temperature increase provides another route for driving a prepared critical state out of metastability without further changing the applied magnetic field. In this context, previous studies have explored the effects of imposed temperature gradients and localized heating on vortex motion and flux penetration. Goldstein and Moulton experimentally demonstrated that an imposed temperature gradient can depin trapped vortices in Nb films \cite{goldstein_thermally_1989}, although such depinning does not by itself imply the occurrence of a dendritic avalanche. Direct evidence of thermally triggered dendritic avalanches was provided by Leiderer et al., who used a nanosecond laser pulse focused on a region of high shielding current to initiate an abrupt, branched redistribution of magnetic flux in a YBCO film under a constant applied field \cite{leiderer_nucleation_1993}. Subsequent experiments showed that laser-induced flux penetration could be either smooth or dendritic, depending on temperature and applied field \cite{bolz_dendritic_2003}. In the latter case, the resulting patterns resembled those observed during field-driven avalanches in both high- and low-\(T_c\) superconducting films \cite{baruch-el_dendritic_2016,colauto_boundaries_2008,colauto_mapping_2007}. Complementing these experimental findings, numerical simulations by Vestgården et al. investigated the response of a partially penetrated Bean critical state to an edge-localized heat pulse applied after the magnetic-field ramp had been stopped. The simulated responses ranged from stable behavior to strongly branched avalanches, depending on the balance between Joule heating and heat removal through lateral diffusion and transfer to the substrate, as well as on the initial flux-penetration depth \cite{vestgarden_diversity_2013}.

In this work, we combine magneto-optical imaging and dc magnetometry to investigate the stability of metastable critical states in 200-nm-thick Nb films subjected to three distinct perturbations: perpendicular magnetic-field sweeps, transport-current pulses, and temperature ramps at constant applied field. We first characterize the thermomagnetic instability region under applied-field sweeps and correlate dendritic flux penetration observed by magneto-optical imaging with discontinuities in the magnetic moment. We then examine how transport-current pulses redistribute magnetic flux in critical states prepared within both the thermomagnetically unstable and stable regimes, and determine the dependence of the lower threshold field \(H_1^{\mathrm{th}}\) on the pulse amplitude \(I_{\mathrm{app}}\) for samples of different widths. Finally, we show that increasing the temperature at constant applied field can also destabilize a previously prepared critical state, producing discrete dendritic avalanches below \(T_{\mathrm{th}}\) and a smooth redistribution of magnetic flux once the system enters the thermomagnetically stable regime. Taken together, these results show that magnetic field, transport current, temperature, and sample geometry jointly determine whether a metastable critical state undergoes an abrupt thermomagnetic avalanche or evolves through a gradual redistribution of magnetic flux. This unified picture provides a framework for assessing the stability of superconducting thin films subjected to different electromagnetic and thermal perturbations.

\section{Materials and Methods}

Samples with different geometries were patterned by optical lithography from a 200-nm-thick Nb film deposited on a 4-inch-diameter Si(100) substrate by dc magnetron sputtering in an AJA Orion-8 UHV chamber with a base pressure below $2\times10^{-8}$~Torr. The film was patterned into five pairs of structures with matching rectangular active areas. Each pair comprised an electrically isolated rectangular sample and a second sample with an identical rectangular active area connected along its two short edges to arrays of current-injection channels. These channels enabled transport-current pulses to be injected into the rectangular active area. All rectangular active areas were \(l=2.5\)~mm long, with widths \(w\) = 0.25, 0.50, 0.75, 1.0, and 2.0~mm. 

For convenience, the samples are identified according to their electrical configuration and active width \(w\). Electrically isolated samples are denoted \(\mathrm{Nb\mbox{-}I}_{w}\), whereas samples connected to the current-injection channels are denoted \(\mathrm{Nb\mbox{-}C}_{w}\), with \(w\) expressed in millimeters. For example, \(\mathrm{Nb\mbox{-}I}_{2.0}\) and \(\mathrm{Nb\mbox{-}C}_{2.0}\) denote the isolated and connected samples, respectively, with an active area of \(2.5 \times 2.0~\mathrm{mm}^2\).

The electrically isolated samples were first characterized by magneto-optical imaging (MOI), after which the \(\mathrm{Nb\mbox{-}I}_{2.0}\) sample was separated from the substrate by cutting for dc magnetometry measurements.
The samples connected to the current-injection channels were investigated by MOI during the transport-current-pulse experiments.

MOI experiments were performed using a conventional Faraday-effect technique \cite{vlasko-vlasov_magneto-optical_1999,Polyanskii_magneto-optical_2004}. The samples were mounted directly on the cold finger of an Oxford MicrostatHe-R optical cryostat using a thin layer of Dow Corning grease to provide thermal contact. An in-plane-magnetized Bi-substituted ferrite-garnet film was placed directly on the sample surface to serve as the magneto-optical indicator. A magnetic field was applied perpendicular to the sample plane using a pair of split coils, while the temperature was monitored and regulated with an Oxford Instruments ITC503S controller. Magneto-optical images were acquired with an Olympus BX-LRA-2 microscope equipped with a U-PO3 polarizer, a U-AN360-3 analyzer, and a 2$\times$ EO M Plan Apo long-working-distance objective (Edmund Optics), coupled to a QImaging Retiga 4000R CCD camera. Variations in the magneto-optical contrast provide a spatial map of the local perpendicular magnetic flux density.

Complementary dc magnetization measurements were performed using a Quantum Design MPMS-5S SQUID magnetometer. For the transport-current experiments, a ring-shaped copper-clad phenolic printed circuit board was positioned around the sample and connected by soldered wires to the cryostat wiring. Electrical connections between the sample and the copper pads on the circuit board were established using aluminum wire bonds made with a TPT HB05 wire bonder. Transport-current pulses were supplied by a Keithley 6221 current source.

\begin{figure}[t!]
\centering\includegraphics[width=1.0 \linewidth]{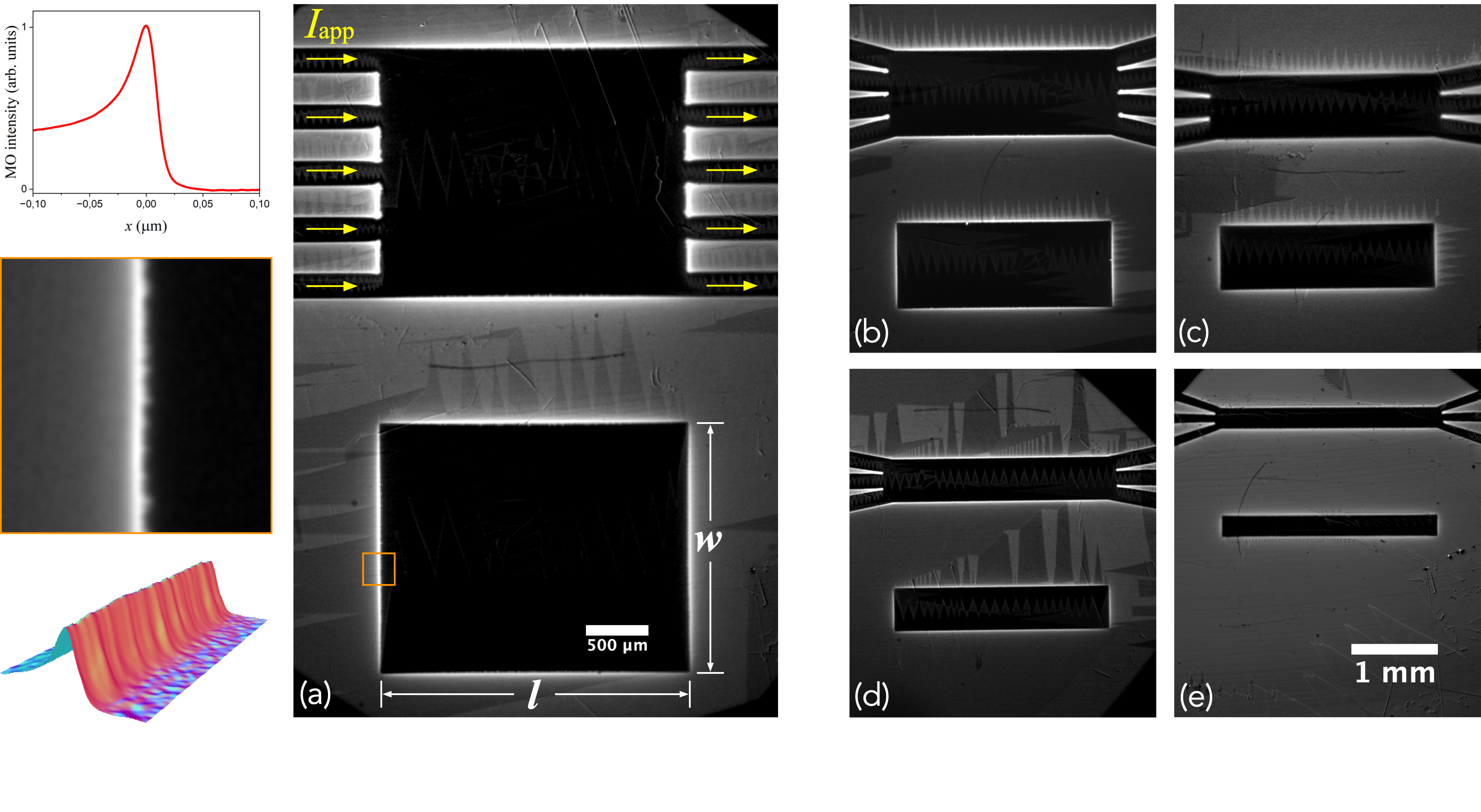}
\caption{Magneto-optical images of the five sample pairs investigated in this work. (a) Electrically connected sample \(\mathrm{Nb\mbox{-}C}_{2.0}\) (top) and isolated sample \(\mathrm{Nb\mbox{-}I}_{2.0}\) (bottom), imaged at \(T=2.5~\mathrm{K}\) and \(H_{\mathrm{app}}=15.0~\mathrm{Oe}\). The yellow arrows indicate the direction of the applied current \(I_{\mathrm{app}}\) through the patterned channels of \(\mathrm{Nb\mbox{-}C}_{2.0}\). The orange square marks a region near the edge of \(\mathrm{Nb\mbox{-}I}_{2.0}\), shown in an enlarged view to the left of panel~(a). The corresponding MO-intensity profile and a three-dimensional representation of the intensity distribution are shown above and below the enlarged image, respectively. The dimensions \(l\) and \(w\) define the length and width of the active rectangular area. (b)--(e) Sample pairs with \(w=1.0\), \(0.75\), \(0.50\), and \(0.25~\mathrm{mm}\), respectively, with the connected sample \(\mathrm{Nb\mbox{-}C}_{w}\) positioned above the corresponding isolated sample \(\mathrm{Nb\mbox{-}I}_{w}\). Panels~(b)--(e) share the same scale.}
\label{schematic}
\end{figure}

Figure~\ref{schematic} presents magneto-optical (MO) images of the five sample pairs investigated in this work. Panel~(a) shows samples \(\mathrm{Nb\mbox{-}C}_{2.0}\) (top) and \(\mathrm{Nb\mbox{-}I}_{2.0}\) (bottom), imaged at a temperature of \(T=2.5~\mathrm{K}\) under an applied magnetic field of \(H_{\mathrm{app}}=15.0~\mathrm{Oe}\). Both samples have the same active rectangular area, with dimensions \(l \times w\), but \(\mathrm{Nb\mbox{-}C}_{2.0}\) also includes patterned extensions that form the current-injection channels connecting the active region to the external current source. The arrows indicate the direction of the applied current \(I_{\mathrm{app}}\) through these channels. A small region near one edge of the electrically isolated sample \(\mathrm{Nb\mbox{-}I}_{2.0}\), outlined by the orange square, is shown in an enlarged view to the left of panel~(a), between the MO-intensity profile above and the three-dimensional surface plot below, to illustrate the spatial variation of the MO signal near the sample boundary. The MO-intensity profile exhibits a pronounced maximum at the sample edge and decreases sharply toward the interior. This edge enhancement arises from the local increase in the perpendicular magnetic field caused by the shielding currents and the strong demagnetizing effects characteristic of thin superconducting films \cite{Zeldov_magnetization_1994, Shantsev_thin_1999}. The observed profile is consistent with a partially penetrated critical state. Complementing this transverse profile, the three-dimensional surface plot reveals spatial modulations of the edge-enhanced MO signal along the selected edge segment. The intensity ridge exhibits undulations along the edge, consistent with a nonuniform local magnetic-field distribution, thus providing a qualitative picture of spatial variations not captured by a single transverse line profile. Panels~(b)--(e) show the remaining sample pairs, with progressively smaller widths \(w=1.0\), \(0.75\), \(0.50\), and \(0.25~\mathrm{mm}\), respectively. In each panel, the electrically connected sample \(\mathrm{Nb\mbox{-}C}_{w}\) is positioned above the corresponding isolated sample \(\mathrm{Nb\mbox{-}I}_{w}\).

\section{Results and discussion}

\subsection{Applied magnetic-field sweeps}

\begin{figure}[t!]
\centering
\includegraphics[width=1.0\linewidth]{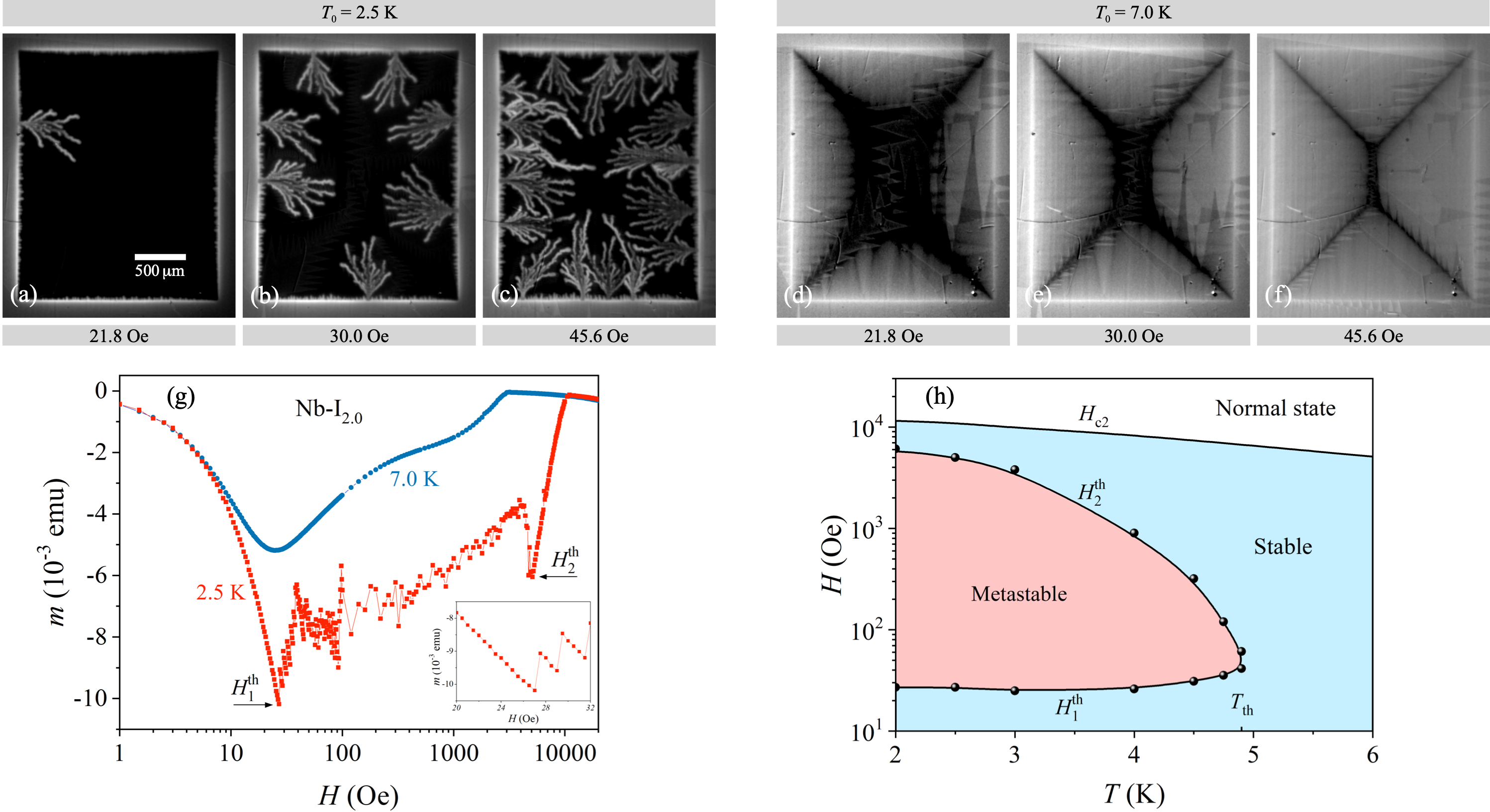}
\caption{Magneto-optical images, magnetic response, and \(H\)--\(T\) stability diagram of sample \(\mathrm{Nb\mbox{-}I}_{2.0}\).
(a)--(c) Magneto-optical images acquired during increasing perpendicular applied-field sweeps at \(T_0=2.5~\mathrm{K}\) for \(H=21.8\), \(30.0\), and \(45.6~\mathrm{Oe}\), respectively, showing magnetic-flux penetration through dendritic avalanches.
(d)--(f) Corresponding flux distributions at \(T_0=7.0~\mathrm{K}\) for the same field values, showing smooth flux penetration.
(g)~Isothermal magnetic-moment curves, \(m(H)\), measured at \(T_0=2.5\) and \(7.0~\mathrm{K}\) after zero-field cooling. At \(T_0=2.5~\mathrm{K}\), discontinuities associated with dendritic flux avalanches occur between the lower and upper threshold fields, \(H_1^{\mathrm{th}}\) and \(H_2^{\mathrm{th}}\), respectively. The inset shows an enlarged view of the first discontinuity. At \(T_0=7.0~\mathrm{K}\), the magnetic moment evolves smoothly with increasing field.
(h) \(H\)--\(T\) diagram constructed from the threshold fields determined from \(m(H)\) isotherms measured at different temperatures. The region bounded by \(H_1^{\mathrm{th}}(T)\) and \(H_2^{\mathrm{th}}(T)\) defines the metastable region, where critical states are susceptible to thermomagnetic flux avalanches. The characteristic threshold temperature \(T_{\mathrm{th}}\) marks the upper temperature limit of this region, above which no flux avalanches are observed during the applied-field sweeps. The thermomagnetically stable superconducting region extends up to \(H_{\mathrm{c2}}(T)\), above which the sample is in the normal state.}
\label{MOI-mxH}
\end{figure}

Dendritic flux avalanches can occur in superconducting films during applied-field sweeps, even at low field-sweep rates.
Figure~\ref{MOI-mxH} illustrates this behavior by presenting the magnetic-flux penetration and magnetic response of sample \(\mathrm{Nb\mbox{-}I}_{2.0}\) under perpendicular applied-field sweeps.
For each field sweep, the sample was first heated above \(T_{\mathrm{c}}\) and then zero-field cooled (ZFC) to the selected temperature \(T_0\).
The magnetic field was subsequently applied perpendicular to the film plane and increased from zero at a rate of \(\mathrm{d}H/\mathrm{d}t\sim0.2~\mathrm{Oe\,s^{-1}}\), while magneto-optical images were acquired at selected field values to follow the evolution of the flux distribution.
Panels (a)--(c) show magneto-optical images acquired at \(T_0=2.5~\mathrm{K}\) for \(H=21.8\), \(30.0\), and \(45.6~\mathrm{Oe}\), respectively, whereas panels (d)--(f) show the corresponding flux distributions at \(T_0=7.0~\mathrm{K}\) for the same applied-field values.
At \(T_0=2.5~\mathrm{K}\), flux penetrates through successive dendritic avalanches, producing an increasing number of branched flux structures as the applied field increases.
In contrast, at \(T_0=7.0~\mathrm{K}\), flux penetration remains smooth, and the central flux-free region gradually shrinks with increasing field.

Complementary isothermal magnetic-moment measurements, \(m(H)\), were performed on sample \(\mathrm{Nb\mbox{-}I}_{2.0}\) using a SQUID magnetometer under analogous ZFC conditions, as shown in Fig.~\ref{MOI-mxH}(g).
At \(T_0=2.5~\mathrm{K}\), the magnetic moment initially evolves smoothly with increasing applied field.
Above a lower threshold field, \(H_1^{\mathrm{th}}(T)\), abrupt discontinuities appear and persist up to an upper threshold field, \(H_2^{\mathrm{th}}(T)\).
The inset shows an enlarged view of the first magnetic-moment jump.
The field at which this first discontinuity occurs is comparable to that at which the first dendritic avalanche is observed by MOI in Fig.~\ref{MOI-mxH}(a).

These discontinuities arise from the abrupt redistribution of magnetic flux and shielding currents during a dendritic avalanche. As an avalanche propagates into the superconducting film, magnetic flux rapidly penetrates regions that were previously shielded. As a consequence, the shielding-current distribution is rearranged, producing an abrupt reduction in the magnitude of the diamagnetic response and, hence, a discontinuity in the measured magnetic moment. Detailed studies have established a one-to-one correspondence between dendritic flux avalanches observed by magneto-optical imaging and magnetic-moment jumps in superconducting films \cite{colauto_mapping_2007}. Thus, the discontinuities in the \(m(H)\) isotherms provide a macroscopic signature of dendritic avalanche activity.

On the other hand, the \(m(H)\) curve measured at \(T_0=7.0~\mathrm{K}\) is smooth and exhibits no discontinuities, consistent with the absence of dendritic flux penetration observed by MOI in sample \(\mathrm{Nb\mbox{-}I}_{2.0}\) at the same temperature, Fig.~\ref{MOI-mxH}(d)--(f). This behavior is expected because \(T_0=7.0~\mathrm{K}\) lies above \(T_{\mathrm{th}}\).

Figure~\ref{MOI-mxH}(h) presents the \(H\)--\(T\) diagram constructed from magnetic-moment measurements performed on sample \(\mathrm{Nb\mbox{-}I}_{2.0}\). At each temperature, the lower and upper boundaries of the metastable region were identified from the onset and disappearance, respectively, of discontinuities in the corresponding \(m(H)\) isotherm. By repeating this procedure over a series of temperatures, the temperature-dependent threshold fields \(H_1^{\mathrm{th}}(T)\) and \(H_2^{\mathrm{th}}(T)\) were obtained, delimiting this region within the superconducting state. Within this field--temperature range, flux penetration occurs through abrupt avalanche events, whereas outside this region, but below \(H_{\mathrm{c2}}(T)\), the flux distribution evolves smoothly. The two threshold curves merge at \(T_{\mathrm{th}}\), above which no avalanches are observed. Identifying this metastable region is particularly relevant when superconducting films are considered for technological applications under perpendicular applied magnetic fields. The thermomagnetically stable superconducting region extends up to the upper critical field \(H_{\mathrm{c2}}(T)\), above which the sample is in the normal state.

\subsection{Transport-current pulses}

\begin{figure}[t!]
\centering
\includegraphics[width=1.0\linewidth]{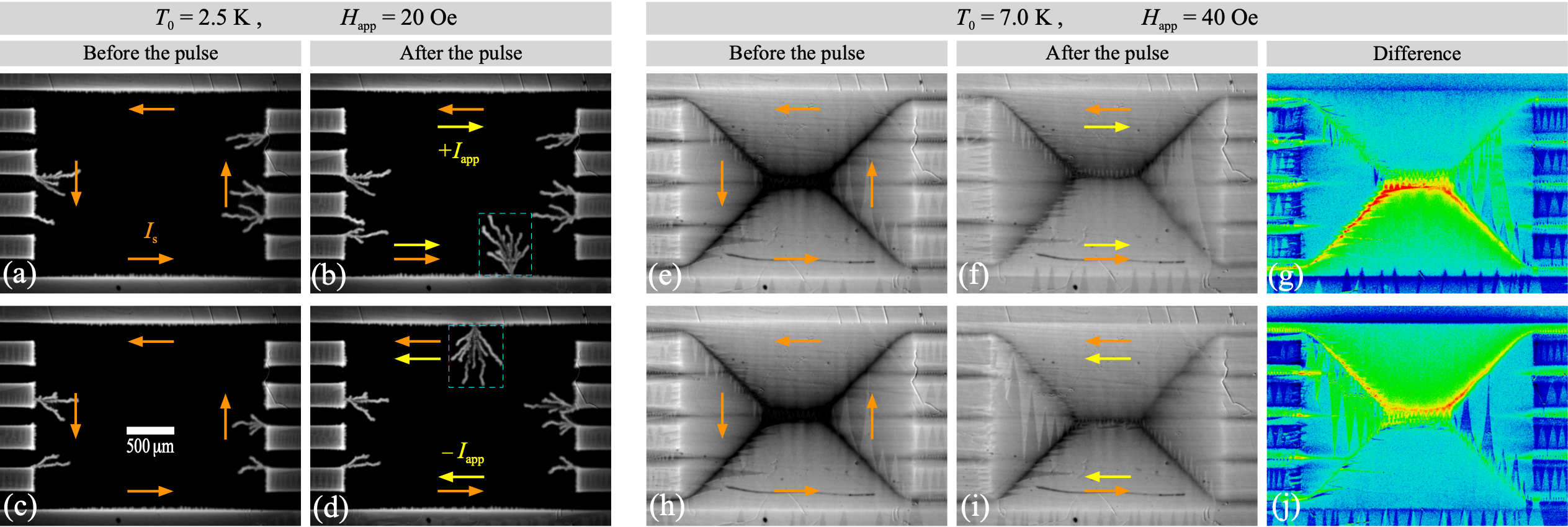}
\caption{Magneto-optical images of the flux redistribution induced by transport-current pulses in sample \(\mathrm{Nb\mbox{-}C}_{2.0}\) within the metastable and stable regions. Panels (a)--(d) were acquired at \(T_0=2.5~\mathrm{K}\) and \(H_{\mathrm{app}}=20~\mathrm{Oe}\). Panels (a) and (b) show the flux distributions before and after, respectively, a current pulse with \(I_{\mathrm{app}}=+1.0~\mathrm{A}\), while panels (c) and (d) show the corresponding distributions for the opposite pulse polarity, \(I_{\mathrm{app}}=-1.0~\mathrm{A}\). The pulse-induced dendritic avalanches are highlighted by the cyan rectangles in panels (b) and (d). Panels (e)--(j) were acquired at \(T_0=7.0~\mathrm{K}\) and \(H_{\mathrm{app}}=40~\mathrm{Oe}\). Panels (e) and (f) show the flux distributions before and after, respectively, a current pulse with \(I_{\mathrm{app}}=+1.0~\mathrm{A}\), and panel (g) shows the corresponding difference image. Panels (h)--(j) present the equivalent sequence for the opposite pulse polarity, \(I_{\mathrm{app}}=-1.0~\mathrm{A}\). The difference images were obtained by subtracting the MO image recorded before the pulse from that recorded after the pulse; reddish and bluish contrasts indicate increases and decreases in MO intensity, respectively, revealing the spatial redistribution of magnetic flux. In all measurements, the pulse duration was \(200~\mathrm{ms}\). Orange arrows indicate the directions of the shielding currents, whereas yellow arrows indicate the direction of the applied transport current.}
\label{MOI-pulse}
\end{figure}

When a critical state is prepared within the metastable region, a transport-current pulse can trigger a local redistribution of magnetic flux through dendritic avalanches. Figure~\ref{MOI-pulse} shows the flux distributions in sample \(\mathrm{Nb\mbox{-}C}_{2.0}\) before and after the application of transport-current pulses at a constant temperature \(T_0\) and a fixed applied magnetic field \(H_{\mathrm{app}}\). For each measurement, the sample was first heated above \(T_{\mathrm{c}}\), zero-field cooled to \(T_0\), and then subjected to a perpendicular magnetic field increased from zero to \(H_{\mathrm{app}}\), thereby preparing the initial critical state. Panels (a) and (b) show the flux distributions at \(T_0=2.5\)~K and \(H_{\mathrm{app}}=20\)~Oe immediately before and after, respectively, the application of a single current pulse with \(I_{\mathrm{app}}=+1.0\)~A and a duration of 200~ms. Panels (c) and (d) show the corresponding images obtained in a separate measurement under the same conditions, but with the opposite pulse polarity.

The orange arrows indicate the directions of the shielding currents in the initial critical state, whereas the yellow arrows indicate the direction of the applied transport current. The transport current breaks the symmetry between the two longitudinal edges of the sample. Along one edge, the transport and shielding currents flow in the same direction and therefore add, increasing the local sheet-current density. Along the opposite edge, they flow in opposite directions and partially compensate each other. As a result, dendritic avalanches are preferentially triggered at the edge where the two current contributions add. Reversing the pulse polarity reverses this asymmetry and shifts the avalanche activity to the opposite edge, as highlighted by the cyan rectangles in panels (b) and (d). Additional avalanches are observed near the sharp corners \cite{colauto_limiting_2013, vestgarden_cascade_2015} of the current-injection channels, where current crowding locally enhances the sheet-current density and facilitates flux penetration and avalanche nucleation \cite{hortensius_critical-current_2012}.

Figure~\ref{MOI-pulse}(e)--(j) shows the flux redistribution induced by transport-current pulses when the initial critical state is prepared within the stable region. For these measurements, the sample was heated above \(T_{\mathrm{c}}\), zero-field cooled to \(T_0=7.0\)~K, and then subjected to a perpendicular magnetic field increased from zero to the fixed value \(H_{\mathrm{app}}=40\)~Oe. Panels (e) and (f) show the flux distributions immediately before and after, respectively, the application of a 200~ms current pulse with \(I_{\mathrm{app}}=+1.0\)~A. In contrast to the behavior observed at lower temperature, no dendritic avalanche is triggered. Instead, the pulse produces a smooth and spatially asymmetric redistribution of magnetic flux, predominantly along one half of the sample. This redistribution is emphasized in the difference image in panel (g), obtained by subtracting the MO image acquired before the pulse from that acquired after the pulse. The reddish and bluish contrasts correspond to regions of increased and decreased MO intensity, respectively, thereby revealing the spatial redistribution of magnetic flux produced by the pulse. The pronounced contrast near the pre-existing flux front indicates that the pulse drives flux toward the sample interior and displaces the front, with the largest redistribution occurring in its vicinity.

The effect of the current direction was examined by repeating the measurement under the same conditions with the opposite pulse polarity, \(-I_{\mathrm{app}}\). Panels (h) and (i) show the flux distributions immediately before and after the pulse, respectively, while panel (j) shows the corresponding difference image. Reversing the current polarity reverses the spatial asymmetry of the flux response, with the most pronounced redistribution now occurring along the opposite half of the sample. This behavior results from the superposition of the transport and shielding currents. Along one longitudinal edge, the two current contributions add, increasing the local sheet-current density and enhancing vortex motion toward the sample interior, whereas along the opposite edge, they partially compensate each other, suppressing flux motion. Reversing the transport-current direction interchanges these two conditions. Thus, even within the stable region, a transport-current pulse can drive a directional redistribution of the critical-state flux profile without triggering a dendritic instability.

\begin{figure}[t!]
\centering
\includegraphics[width=1.0\linewidth]{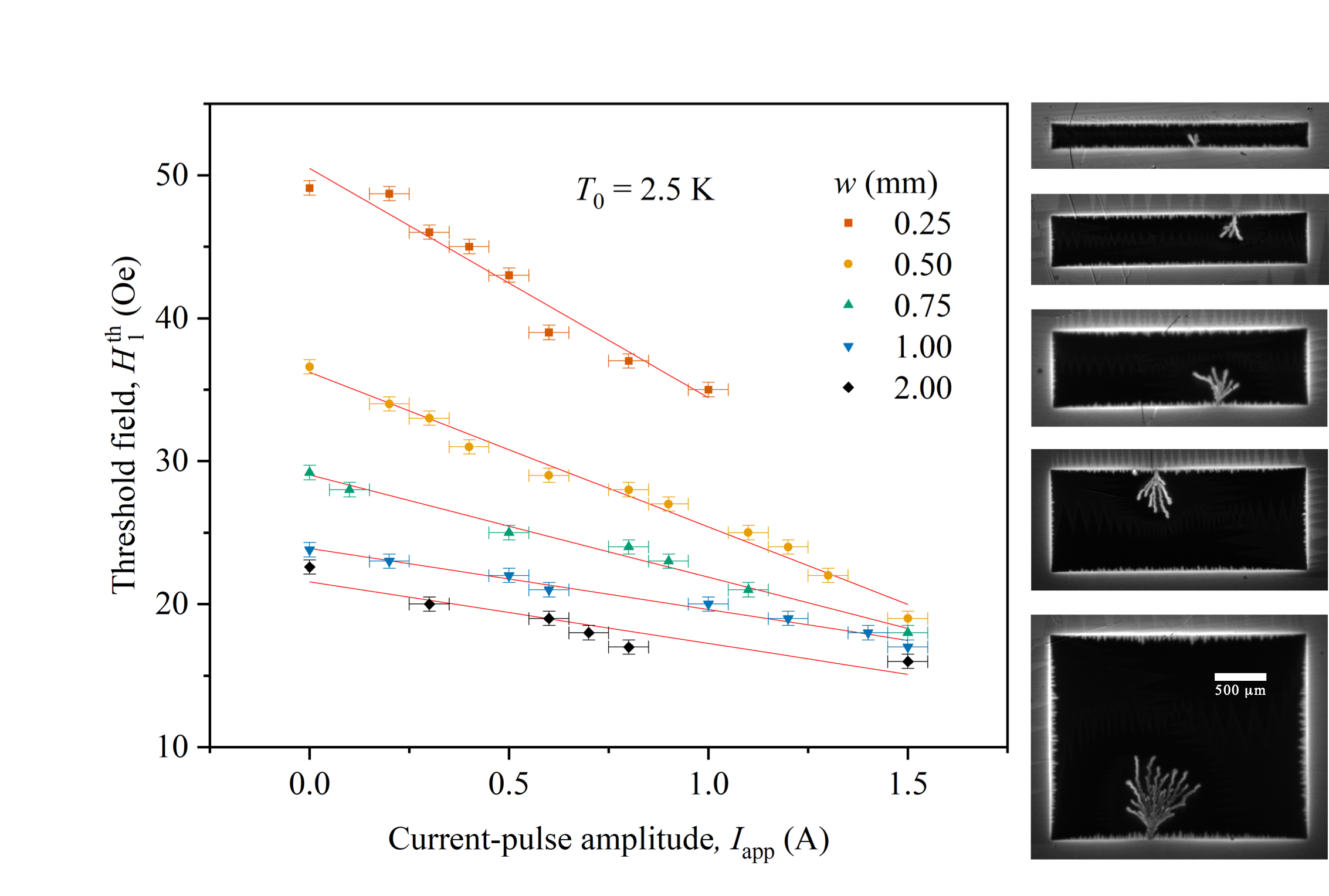}
\caption{Lower threshold field \(H_1^{\mathrm{th}}\) as a function of the current-pulse amplitude \(I_{\mathrm{app}}\) for samples of different widths \(w\) at \(T_0=2.5\)~K. The zero-current reference points, \(H_1^{\mathrm{th}}(I_{\mathrm{app}}=0)\), were obtained from field sweeps on the isolated samples, \(\mathrm{Nb\mbox{-}I}_{w}\), whereas the points measured under applied current were obtained from current-pulse-induced avalanches in the corresponding samples connected to the current-injection channels, \(\mathrm{Nb\mbox{-}C}_{w}\). The straight lines are linear fits to the experimental data. The magneto-optical images on the right show the first dendritic avalanche observed during the field sweep of each isolated sample. From top to bottom, the images correspond to \(w=0.25\), 0.50, 0.75, 1.00, and 2.00~mm, with \(H_1^{\mathrm{th}}=49.1\), 36.6, 29.2, 23.8, and 22.6~Oe, respectively.
}
\label{HvsIandMOI}
\end{figure}

The onset of dendritic avalanches depends on the applied magnetic field, temperature, sample width, and preparation of the critical state. Figure~\ref{HvsIandMOI} shows the threshold field \(H_1^{\mathrm{th}}\) as a function of the current-pulse amplitude \(I_{\mathrm{app}}\) for samples of different widths at \(T_0=2.5\)~K. All threshold values were determined from magneto-optical images.

The zero-current reference values were measured on the isolated samples, \(\mathrm{Nb\mbox{-}I}_{w}\). Each sample was heated above \(T_{\mathrm{c}}\), zero-field cooled to \(T_0\), and then subjected to a slowly increasing perpendicular magnetic field. The field at which the first dendritic avalanche appeared was taken as \(H_1^{\mathrm{th}}(I_{\mathrm{app}}=0)\). The images in the right-hand column show the corresponding first avalanches for \(w=0.25\), 0.50, 0.75, 1.00, and 2.00~mm, occurring at \(H_1^{\mathrm{th}}=49.1\), 36.6, 29.2, 23.8, and 22.6~Oe, respectively. Overall, the threshold field increases as the sample width decreases, consistent with the width dependence reported for the onset of dendritic avalanches \cite{denisov_onset_2006}.

The points measured under applied current were obtained from the corresponding samples connected to the current-injection channels, \(\mathrm{Nb\mbox{-}C}_{w}\). To determine the next point in each series, a fixed applied field \(H_{\mathrm{app}}\) slightly below the zero-current threshold was selected. For this purpose, the sample was first heated above \(T_{\mathrm{c}}\), zero-field cooled to \(T_0\), and brought to the selected \(H_{\mathrm{app}}\). A single current pulse was then applied. The initial critical state was independently re-prepared for each pulse amplitude, which was increased in steps of \(\Delta I_{\mathrm{app}}=0.1\)~A until a dendritic avalanche was observed. The lowest tested pulse amplitude that triggered an avalanche, together with the corresponding \(H_{\mathrm{app}}\), defined a threshold point \(H_1^{\mathrm{th}}(I_{\mathrm{app}})\) in Fig.~\ref{HvsIandMOI}. To obtain the next point, \(H_{\mathrm{app}}\) was reduced slightly below the preceding threshold value, and the procedure was repeated. This sequence was continued up to the largest pulse amplitude for which no measurable change in the sample temperature was detected.

For every sample width, \(H_1^{\mathrm{th}}\) decreases as \(I_{\mathrm{app}}\) increases. The straight lines are linear fits to the experimental data and describe the approximately linear dependence observed over the investigated current range. Such a trend is physically reasonable because the self-field associated with the applied transport current scales with \(I_{\mathrm{app}}\). This current-induced self-field is superimposed on the local magnetic field associated with the shielding currents and the externally applied field, so that the local conditions for avalanche nucleation can be reached at a lower \(H_{\mathrm{app}}\). At the same time, the threshold is also influenced by the redistribution of shielding currents and by the dynamics of the thermomagnetic instability.

\subsection{Temperature ramps}

Flux avalanches can also be triggered by gradually increasing the temperature of a sample initially prepared in a metastable critical state. To establish this state, the sample is first zero-field cooled (ZFC) from above \(T_{\mathrm{c}}\) to an initial temperature \(T_0<T_{\mathrm{th}}\). The field \(H_{\mathrm{app}}\) is then applied to generate a flux distribution sustained by persistent shielding currents. Subsequently, \(H_{\mathrm{app}}\) is held constant while the sample temperature is gradually increased. As the temperature rises, the critical current density and the pinning strength decrease, promoting vortex redistribution and, within the metastable region, the occurrence of abrupt flux avalanches.

\begin{figure}[t!]
\centering
\includegraphics[width=1.0\linewidth]{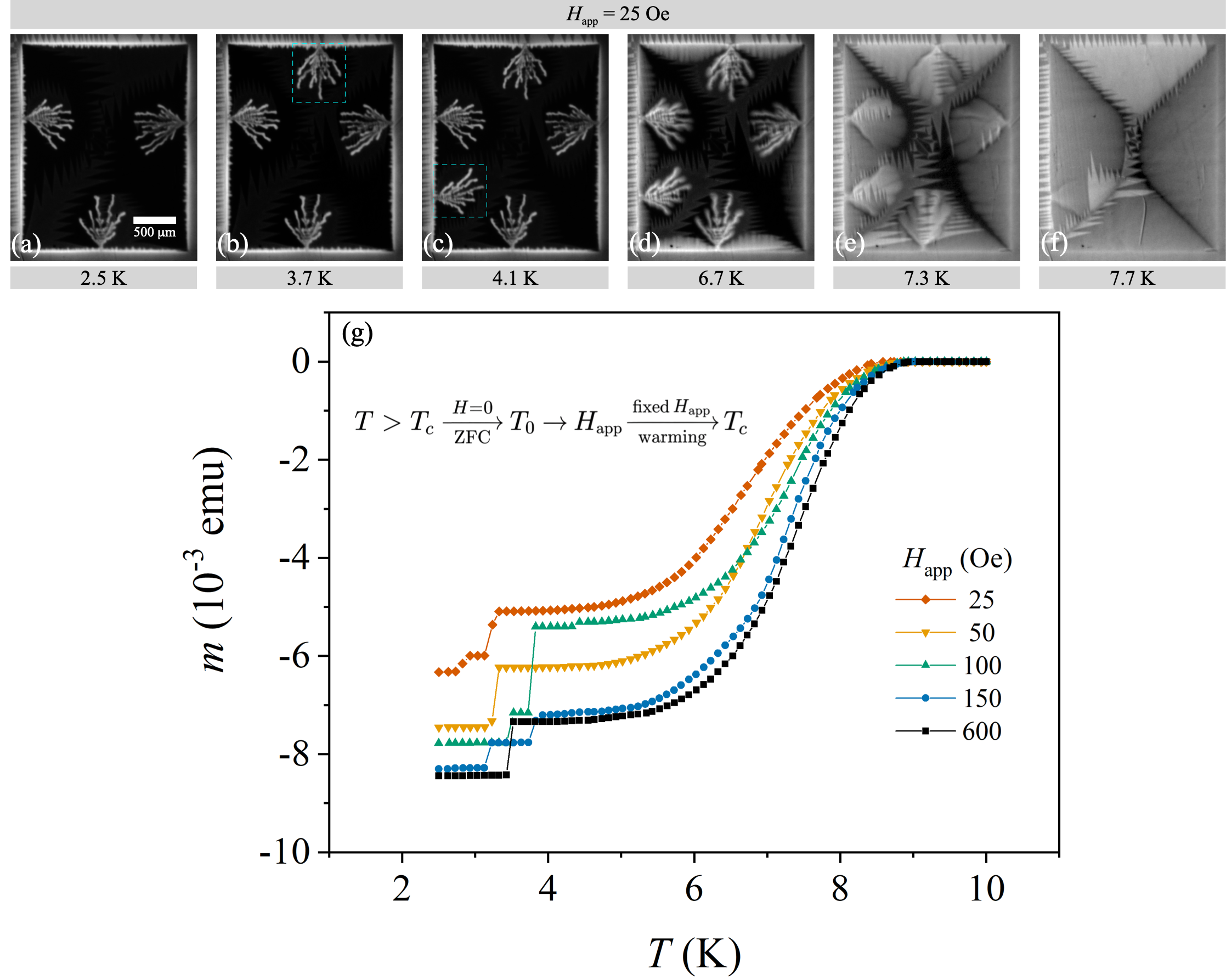}
\caption{Temperature-induced flux redistribution in sample \(\mathrm{Nb\mbox{-}I}_{2.0}\).
(a)--(f) Magneto-optical images acquired during warming at a constant perpendicular applied field \(H_{\mathrm{app}}=25\)~Oe, at \(T=2.5\), \(3.7\), \(4.1\), \(6.7\), \(7.3\), and \(7.7\)~K, respectively. The initial critical state in (a) was prepared by zero-field cooling the sample to \(T_0=2.5\)~K, followed by increasing the perpendicular applied field to \(H_{\mathrm{app}}=25\)~Oe. The field was then held constant while the sample was warmed at a rate of \(1~\mathrm{K\,min^{-1}}\). The dashed boxes in (b) and (c) highlight dendritic avalanches triggered during warming. Above \(T_{\mathrm{th}}\), the pre-existing dendritic structures progressively broaden and lose their sharp contrast, while the flux distribution evolves smoothly, as shown in (d)--(f). (g) Magnetic moment \(m(T)\) recorded during warming at different fixed values of \(H_{\mathrm{app}}\), following zero-field cooling to \(T_0=2.5\)~K. The step-like discontinuities correspond to the global magnetic signatures of abrupt flux-redistribution events.}
\label{rampingT}
\end{figure}

Figure~\ref{rampingT}(a)--(f) shows the evolution of the magnetic-flux distribution in sample \(\mathrm{Nb\mbox{-}I}_{2.0}\) during heating at a constant applied field. Panel (a) displays the initial critical state, prepared at \(T_0=2.5\)~K by increasing the perpendicular applied field to \(H_{\mathrm{app}} = 25\)~Oe. Three dendritic structures are already present in this image, having formed during the preceding field ramp at constant temperature. The field was then held constant while the sample was heated at a rate of \(1~\mathrm{K\,min^{-1}}\), with images acquired at temperature intervals of \(\Delta T = 0.2\)~K. Panel (b), recorded at \(T=3.7\)~K, reveals the appearance of an additional dendritic branch nucleated at the upper edge of the sample, as highlighted by the cyan rectangle. A second thermally triggered avalanche occurred at \(T=4.1\)~K, as shown in panel (c). The appearance of new dendritic structures during warming demonstrates that a metastable critical state can become thermomagnetically unstable solely as a consequence of the temperature increase, even when the applied magnetic field remains unchanged.

These events can be understood in terms of the competition between the Lorentz force per unit length, \(f_{\mathrm{L}}=J\Phi_0\), exerted on vortices by the persistent shielding currents, and the effective maximum pinning force per unit length, \(f_{\mathrm{p,max}}=J_c\Phi_0\), where \(\Phi_0\) is the magnetic-flux quantum and \(J\) is perpendicular to the vortex axis.
As the temperature increases, vortex pinning weakens, as demonstrated experimentally in Nb~\cite{park_vortex_1992, aladyshkin_magnetic_2025}, reducing \(J_c\) and hence \(f_{\mathrm{p,max}}\).
The shielding-current distribution, however, does not adjust instantaneously to the evolving critical-state condition. As a result, the ratio \(f_{\mathrm{L}}/f_{\mathrm{p,max}} = J/J_c\) increases and may locally exceed unity, thereby initiating vortex motion. The resulting dissipation produces additional heating and further reduces \(J_c\) \cite{wipf_magnetic_1967,swartz_model_1968}, establishing a positive thermomagnetic feedback that can develop into an abrupt flux avalanche \cite{mints_critical_1981, vestgarden_nucleation_2018}. Similar thermally triggered avalanches were observed in additional measurements performed at other fixed applied fields within the metastable region.

The evolution of the flux distribution during heating depends on the region accessed in the \(H\)--\(T\) diagram. Once the temperature exceeds \(T_{\mathrm{th}}\), the system enters the stable region, and the magnetic flux redistributes smoothly rather than through additional avalanches. Accordingly, the pre-existing dendritic structures progressively broaden and lose their sharp contrast, as observed at \(6.7\) and \(7.3\)~K in panels (d) and (e), respectively. As the temperature approaches \(T_{\mathrm{c}}\), the continued reduction in \(J_c\) and in the pinning strength allows further relaxation of the flux-density gradients. Consequently, the flux distribution gradually develops an approximately rectangular envelope reflecting the sample geometry, as shown at \(7.7\)~K in panel (f). This redistribution is promoted by the progressive weakening of the shielding currents sustaining the critical state, together with vortex--vortex interactions and the geometric constraints imposed by the sample boundaries.

Thermally triggered flux avalanches were also detected by dc magnetic-moment measurements performed on the same sample, \(\mathrm{Nb\mbox{-}I}_{2.0}\). Figure~\ref{rampingT}(g) presents \(m(T)\) curves recorded during warming at different fixed values of \(H_{\mathrm{app}}\). For each curve, the sample was zero-field cooled from above \(T_{\mathrm{c}}\) to \(T_0=2.5\)~K. A perpendicular field \(H_{\mathrm{app}}\) was then set, and \(m(T)\) was recorded while the temperature was increased at a constant rate of \(1~\mathrm{K\,min^{-1}}\). Step-like discontinuities appear only at field--temperature conditions lying within the metastable region delimited by \(H_1^{\mathrm{th}}(T)\) and \(H_2^{\mathrm{th}}(T)\) in the \(H\)--\(T\) diagram. Outside this region, the magnetic moment evolves smoothly with temperature.

The field--temperature range over which these discontinuities occur agrees with that in which dendritic avalanches are observed by MOI. This correspondence supports the identification of the steps in the \(m(T)\) curves as the global magnetic signatures of abrupt flux-redistribution events. Whereas MOI directly reveals the spatial morphology of individual dendritic avalanches, magnetic-moment measurements detect the corresponding changes in the total magnetic moment of the sample. Because avalanche nucleation is inherently stochastic, the number, magnitude, and onset temperature of the discontinuities may vary among repeated measurements performed under nominally identical conditions.

Although temperature-triggered avalanches were less frequent than field-triggered events under the conditions investigated here, they remain relevant to the operational stability of superconducting films. The present results demonstrate that a metastable critical state can become unstable even at constant applied field when the sample undergoes a temperature excursion. The resulting abrupt vortex redistribution may generate magnetic noise, voltage transients, and additional local heating, potentially compromising the performance of superconducting devices. These observations therefore emphasize the importance of considering both magnetic and thermal perturbations when assessing the stability of superconducting films.

\section{Conclusions}

We investigated the stability of metastable critical states in Nb films subjected to magnetic-field sweeps, transport-current pulses, and temperature ramps. In all three cases, dendritic flux avalanches were observed when perturbations destabilized critical states prepared within the metastable region, whereas magnetic flux redistributed smoothly under conditions corresponding to the stable region. Transport-current pulses were found to produce a directional response governed by the superposition of transport and shielding currents, while the avalanche threshold also depended on the sample width. Temperature variations at constant applied field provided an additional route for destabilizing a previously prepared critical state. Taken together, these results show that magnetic field, current, temperature, and geometry jointly determine the stability of superconducting thin films. This has direct implications for devices based on superconducting films, including Nb, for which reliable operation requires adequate control of magnetic, electrical, and thermal conditions, since even small fluctuations may drive a metastable critical state across the instability boundary.

\ack{The samples were grown at the Laboratório de Conformação Nanométrica (LCN-IF-UFRGS), lithography was carried out at the Laboratório de Micro e Nano Fabricação (MNF/LNNano/CNPEM, Proposals~16254 and 24642), and structural characterization was performed at the Laboratório de Corte e Orientação de Cristais (LCOC/LNLS/CNPEM, Proposal~20262659). This work was supported by the São Paulo Research Foundation (FAPESP, Grants~2017/24786-4, 2021/08781-8, and 2025/23429-0) and the Conselho Nacional de Desenvolvimento Científico e Tecnológico (CNPq, Grants~151569/2012-6, 302586/2018-0, 434797/2018-9, 431974/2018-7, and 306894/2022-0). We also acknowledge support from the INCT Advanced Quantum Materials project, funded by the Brazilian agencies CNPq (Proc.~408766/2024-7), FAPESP (Proc.~2025/27091-3), and CAPES.}

\roles{
Danusa do Carmo (\orcid{0000-0002-4131-7560}): Conceptualization,
Data curation, Formal analysis, Investigation, Methodology,
Writing -- original draft, Writing -- review \& editing.
Antonio Marcos Helgueira de Andrade (\orcid{0000-0001-5888-9680}):
Funding acquisition, Investigation, Resources, Writing -- review \& editing.

Ana Augusta Mendonça de Oliveira (\orcid{0000-0002-5171-7525}):
Conceptualization, Formal analysis, Methodology, Resources,
Writing -- review \& editing.

Wilson Aires Ortiz (\orcid{0000-0002-7778-0979}):
Funding acquisition, Formal analysis, Project administration, Resources,
Supervision, Writing -- review \& editing.

Fabiano Colauto (\orcid{0000-0002-2739-8931}):
Conceptualization, Data curation, Formal analysis, Funding acquisition,
Methodology, Project administration, Resources, Supervision, Visualization,
Writing -- original draft, Writing -- review \& editing.
}

\data{Data availability statement
The data that support the findings of this study are available upon reasonable request from the corresponding author.}

\bibliographystyle{iopart-num}
\bibliography{references}

\end{document}